\documentclass{article}

\usepackage{arxiv}

\usepackage[utf8]{inputenc}
\usepackage[T1]{fontenc}
\usepackage{url}
\usepackage{booktabs}
\usepackage{microtype}
\usepackage[round]{natbib}      

\usepackage{graphicx}
\graphicspath{{figures/}}
\usepackage{bm}
\usepackage{amsmath}
\usepackage{amssymb}
\usepackage{xcolor}
\usepackage{hyperref}
\hypersetup{colorlinks=true,linkcolor=blue,citecolor=blue,urlcolor=blue}

\newcommand{\du}{\delta\bm{u}}
\newcommand{\dU}{\delta\bm{U}}
\newcommand{\Es}{\mathbb{E}}
\newcommand{\lcoh}{\lambda_{\rm coh}}
\newcommand{\lcohG}{\lambda_{{\rm coh},\mathcal{G}}}
\newcommand{\lref}{\lambda_{\rm ref}}
\newcommand{\lmem}{\lambda_{\rm mem}}
\providecommand{\backsection}[2][Acknowledgements]{\par\vskip3pt\noindent{\small\textbf{#1.} #2}\par}

\DeclareMathAlphabet{\mathsfbi}{OT1}{phv}{b}{it}    

\numberwithin{equation}{section}          
\bibpunct{(}{)}{;}{a}{}{,}                
\usepackage[labelsep=period]{caption}     

\renewcommand{\shorttitle}{A ladder of chaos}

\title{A ladder of chaos: coherent finite-time sensitivity of turbulence conditioned on large scales}

\author{
  Hongyi Ke \\
  Department of Aerospace Engineering\\
  San Diego State University\\
  San Diego, CA 92182, USA
  \And
  Qi Wang\thanks{Corresponding author: \texttt{qwang4@sdsu.edu}} \\
  Department of Aerospace Engineering\\
  San Diego State University\\
  San Diego, CA 92182, USA
}

\date{}

\begin{document}

\maketitle

\begin{abstract}
Turbulence amplifies infinitesimal perturbations at its leading Lyapunov exponent. How much of this sensitivity is shared by flows with identical large-scale evolution but different small-scale motions? In direct numerical simulations of forced homogeneous turbulence, we construct ensembles that share the evolution of the Fourier components up to a cutoff wavenumber $k_c$, using adjoint-based adjustment of the small scales and direct insertion of the large scales. An unbiased U-statistic for the coherent energy enables estimation of its growth rate with small ensembles, whereas direct averaging requires exponentially more members as the horizon increases. Individual tangent responses to a common perturbation grow at approximately the reference rate, but their loss of alignment lowers the growth rate of the ensemble mean. This coherent rate forms a ladder in $k_c$, rising from nearly zero towards the reference rate as the small scales synchronize. Across Reynolds numbers, cutoffs, and constructions, the ratio of coherent to member growth rates approximately follows the fraction of the unresolved base-flow energy shared by the members. An exact energy budget for the coherent and incoherent responses identifies the mechanism: stretching by the unresolved motions amplifies individual responses, whereas advection by the same motions transfers energy from the coherent to the incoherent response, consistent with eddy diffusion. As $k_c$ increases, coherent sensitivity recovers through the collective amplification of perturbations by progressively smaller and faster motions, not merely through reduced cancellation. The tangent of optimal large-eddy simulation approximates the resolved coherent rate at small $k_c$ but overdamps it near synchronization.
\end{abstract}


\section{Introduction}

The leading Lyapunov exponent characterizes the exponential sensitivity of individual turbulent trajectories to infinitesimal perturbations \citep{BoffettaMusacchio2017}. The corresponding amplification of adjoint sensitivities limits the time horizons accessible to gradient-based data assimilation and optimization \citep{Lea2000,ZakiWang2021,Zaki2025,KeYouWang2026}. Because the gradient of a cost function defined over a window of length $T$ grows approximately as $\exp(\lambda_1T)$, variational methods must either shorten the window or lengthen it progressively \citep{Pires1996}, and ensemble estimates of such gradients become dominated by sampling noise \citep{Eyink2004}. Statistical responses can behave very differently: ensemble-averaged responses may decay despite the exponential growth of individual perturbations \citep{CariniQuadrio2010}. Analogous to Reynolds averaging in turbulence modeling, averaging the linearized fields and modeling the effects of unresolved fluctuations can recover smooth adjoint sensitivities from rapidly growing individual adjoints \citep{WangZaki2026}. Between individual trajectory sensitivity and fully averaged statistical response lies an intermediate regime of particular relevance to turbulence modeling and inverse problems, in which the large-scale evolution is prescribed, but the small-scale motions remain unspecified.

The scale dependence of turbulent predictability has been extensively studied through finite-amplitude error growth and finite-size Lyapunov exponents \citep{LeithKraichnan1972,Aurell1996,Boffetta2002}, including the role of strain in error amplification \citep{GeRollandVassilicos2023}. Furthermore, synchronization studies have demonstrated that prescribing sufficiently many large-scale modes can determine the evolution of the remaining small scales \citep{Yoshida2005,Lalescu2013,VelaMartin2021,WangZaki2022,Inubushi2023}. Nevertheless, knowing the evolution of the large scales is not equivalent to knowing how the flow responds to perturbations: two turbulent flows sharing identical large-scale motions may respond very differently to the same infinitesimal perturbation. This raises the question of a conditional butterfly effect: how much of the exponential sensitivity of an individual turbulent trajectory survives ensemble averaging when its large-scale evolution is prescribed but its small-scale motions remain unspecified?

This conditional regime arises whenever a turbulent flow is represented only above a cutoff scale. In data assimilation, observations constrain the large scales while the small scales remain uncertain \citep{ClarkDiLeoni2020}. In large-eddy simulation (LES), the ideal and optimal LES of \citet{LangfordMoser1999} regard the LES field not as a spatially filtered DNS field but as the conditional average of all DNS fields consistent with the resolved scales. The distinction matters for sensitivity: a filtered realization inherits the growth rate $\lambda_1$ of its trajectory, whereas a conditional average need not. The sensitivity relevant to LES is therefore that of a conditional average, the coherent sensitivity examined here. How rapidly it grows across scales also bears on multiscale strategies that constrain the large scales first and the small scales later.

Here we address this question for forced homogeneous turbulence. After introducing the ensembles and the coherent sensitivity (\S\,\ref{sec:form}), we establish a \emph{ladder} of coherent growth rates, relate it to the unresolved motions shared by the members, and identify its mechanism through an exact energy exchange between the coherent and incoherent responses (\S\,\ref{sec:ladder}). Section~\ref{sec:les} discusses the sampling cost, optimal LES and adjoint estimation.

\section{Formulation and numerical experiments}
\label{sec:form}

\subsection{Construction of turbulent ensembles}

\begin{figure}[t]
\centering
\includegraphics[width=\textwidth]{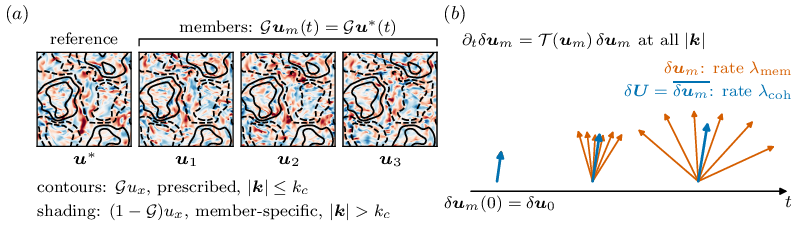}
\caption{Conditioned ensembles and coherent sensitivity. (a) Instantaneous velocity component $u_x$, normalized by its rms, on a plane of the reference flow and three adjoint-built ensemble members at $Re_\lambda\approx200$, $k_c\eta\approx0.09$ and $t=10\,\tau_\eta$, with the shared large scales as contours and the unresolved motions as shading. (b) Schematic of tangent responses to a common initial perturbation, which grow and lose alignment, so that their mean grows more slowly.}
\label{fig:concept}
\end{figure}

We consider the incompressible Navier--Stokes equations in a $2\pi$-periodic box,
\begin{equation}
\partial_t\bm{u}=\mathcal{N}(\bm{u})
\equiv\mathcal{P}\left[\bm{u}\times\bm{\omega}\right]
+\nu\nabla^2\bm{u}+\bm{f},
\label{eq:ns}
\end{equation}
where $\bm{\omega}=\nabla\times\bm{u}$, $\mathcal{P}$ is the solenoidal projection and $\nu$ is the viscosity. The steady forcing $\bm{f}=(-\sin x\cos y,\,\cos x\sin y,\,0)$ of \citet{Inubushi2023} lies within the shells of forced scales $|\bm{k}|\le k_f=2$. The reference Kolmogorov length and time are denoted by $\eta$ and $\tau_\eta$, respectively. Let $\mathcal{G}$ denote the orthogonal projection onto Fourier modes $|\bm{k}|\le k_c$. An ensemble of flows $\bm{u}_m$ shares the large-scale evolution of a reference $\bm{u}^*$,
\begin{equation}
\mathcal{G}\bm{u}_m(t)=\mathcal{G}\bm{u}^*(t),
\label{eq:members}
\end{equation}
while the unresolved scales $\bm{y}_m=(1-\mathcal{G})\bm{u}_m$ of each member evolve under (\ref{eq:ns}). The projection $\mathcal{G}$ thus defines the \emph{conditioning} of the base flows. Figure~\ref{fig:concept}(a) shows a reference flow and three members, which share the large-scale structures but differ in their unresolved motions.

Direct insertion alone leaves the unresolved scales out of balance with the prescribed history: averaged over $[10,25]\,\tau_\eta$, the unresolved energy exceeds the reference by up to $40\%$ and the dissipation by up to $43\%$. The members are therefore constructed in three steps. First, their unresolved scales are initialized with independent random phases and the reference shell energies, and spun up under direct insertion. Second, these modes are adjusted by adjoint-based optimization so that the large scales of each member's free evolution follow the prescribed history, by minimizing $\mathcal{J}_m=\int_0^{T_a}\|\mathcal{G}[\bm{u}_m(t)-\bm{u}^*(t)]\|^2\,\mathrm{d}t$ without insertion. Here $\langle\bm{a},\bm{b}\rangle=\tfrac12\langle\bm{a}\cdot\bm{b}\rangle_V$ and $\|\bm{a}\|^2=\langle\bm{a},\bm{a}\rangle$, where $\langle\cdot\rangle_V$ denotes a volume average. A few adjoint-based data-assimilation loops with quasi-Newton iterations, over progressively increasing horizons up to $T_a$ \citep{Pires1996}, reduce $\mathcal{J}_m$ by factors of $\mathcal{O}(10)$. Third, the prescribed history is enforced by direct insertion \citep{Yoshida2005,Lalescu2013}, which replaces the large-scale modes after each time step. Over the same interval, the adjoint-based adjustment brings the unresolved energy within $13\%$ of the reference and the dissipation within $8\%$, while the members remain distinct. The procedure samples realizations compatible with the prescribed history, without guaranteeing an exact conditional distribution.

Table~\ref{tab:runs} lists the parameters of the adjoint-built ensembles at Taylor-scale Reynolds numbers $Re_\lambda\approx97$, $200$ and $285$. The cutoff is varied from the forcing scales to the onset of synchronization, beyond which the prescribed scales determine the unresolved scales \citep{Yoshida2005,Lalescu2013}. The equations are solved using a pseudo-spectral method with $2/3$-rule de-aliasing and fourth-order Runge--Kutta time integration. To test robustness to the construction, we also consider ensembles generated by direct insertion alone, by spectral nudging \citep{ClarkDiLeoni2020} with a relaxation rate $\alpha=0.3\,\tau_\eta^{-1}$, and by one to sixteen adjoint iterations at a fixed cutoff.

\subsection{Coherent sensitivity}
\label{sec:sim}

A common divergence-free initial perturbation $\du_0$, with random phases, the reference spectrum and unit energy, is applied to all ensemble members and the reference. The perturbations evolve according to the linearized Navier--Stokes equations,
\begin{equation}
\partial_t\du_m=\mathcal{T}(\bm{u}_m)\du_m,\qquad
\mathcal{T}(\bm{u})\du=
\mathcal{P}\left[\bm{u}\times\delta\bm{\omega}
+\du\times\bm{\omega}\right]+\nu\nabla^2\du,
\label{eq:tlm}
\end{equation}
where $\delta\bm{\omega}=\nabla\times\du$.

Averaging the tangent responses over base flows with the same prescribed large-scale evolution gives the coherent response $\dU=\overline{\du_m}$, where the overbar denotes the ensemble average. Figure~\ref{fig:concept}(b) illustrates this averaging. We define the member and coherent energies, $E=\overline{\|\du_m\|^2}$ and $C=\|\dU\|^2$, and their growth rates $\lmem$ and $\lcoh$ as half the least-squares slopes of their logarithms over a stated interval. The reference rate $\lref$ is defined in the same way from the reference tangent. Since $\lcoh=\lmem+\tfrac12\,\mathrm{slope}[\ln(C/E)]$, a reduced coherent growth rate reflects a progressive loss of coherence among the responses, rather than a difference in amplitude alone.

The coherent response can be estimated directly through ensemble averaging, as in \citet{WangZaki2026}. The expected energy of the mean response computed from $M$ independent members is
\begin{equation}
\Es\left\|\frac{1}{M}\sum_{m=1}^M\du_m\right\|^2
=C+\frac{E-C}{M},
\label{eq:finite}
\end{equation}
so that accurate reconstruction of the coherent response requires $M\gg E/C-1$. While we use direct averaging to examine the spatial structure of the coherent response, its energy can be estimated without reconstructing the field, through an unbiased estimator over distinct member pairs,
\begin{equation}
\widehat{C}=\frac{1}{M(M-1)}
\sum_{m\ne m'}\langle\du_m,\du_{m'}\rangle.
\label{eq:est}
\end{equation}
The same distinct-pair average is used for all ensemble-mean quadratic quantities below. Pair and member sums are normalized within each member group before pooling. Growth rates are fitted over $[21,29]\,\tau_\eta$ and normalized by flow-mean reference rates. Error bars reflect the variability between reference histories and between member groups.

\begin{table}
\begin{center}
\def~{\hphantom{0}}
{\footnotesize
\setlength{\tabcolsep}{3.2pt}
\begin{tabular}{lcccccccccc}
$Re_\lambda$ & $N^3$ & $k_{\max}\eta$ & $L/\eta$
& $k_c$ & $k_c\eta$ & $M_{\max}$ & histories & $T_a$
& $\lambda_1\tau_\eta$ & $\lref\tau_\eta$ \\[2pt]
$97$ & $128^3$ & $1.0$ & $60$ & $2$, $4$--$9$
& $0.048$--$0.22$ & $64$ & $4$
& $30$ & $0.112$ & $0.108$ \\
$200$ & $256^3$ & $1.0$ & $140$ & $4$, $6$, $8$, $12$, $14$
& $0.047$--$0.16$ & $32$ & $2$
& $15$ & $0.123$ & $0.127$ \\
$285$ & $384^3$ & $0.8$ & $260$ & $8$, $16$, $21$
& $0.050$--$0.13$ & $16$ & $1$
& $17$ & -- & $0.158$ \\
\end{tabular}}
\caption{Parameters of the adjoint-built ensembles. Here $k_{\max}$ is the largest resolved wavenumber, $L$ is the integral length, $M_{\max}$ is the maximum number of members per reference history, and histories denotes the number of distinct reference histories. The optimization horizon $T_a$ is given in units of $\tau_\eta$. The leading Lyapunov exponent and the reference growth rate over $[21,29]\,\tau_\eta$ are denoted by $\lambda_1$ and $\lref$, respectively.}
\label{tab:runs}
\end{center}
\end{table}

\section{The ladder of coherent sensitivity}
\label{sec:ladder}

\subsection{Recovery of coherent sensitivity and the shared unresolved motions}

\begin{figure}[t]
\centering
\includegraphics[width=\textwidth]{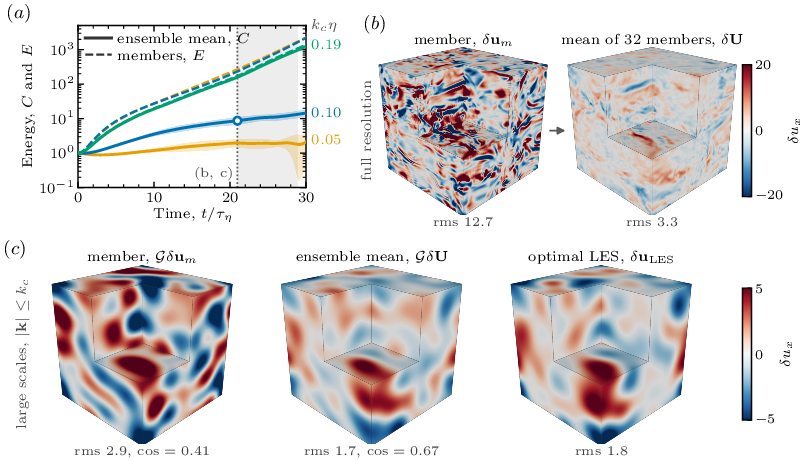}
\caption{Growth and cancellation of perturbations at $Re_\lambda\approx97$. (a) Coherent energy $C$ (solid lines), estimated using (\ref{eq:est}), and mean member energy $E$ (dashed lines) for three cutoffs. Bands indicate variability between two reference histories, and the gray region marks the fitting interval. (b) Instantaneous perturbation velocity $\delta u_x$ of an individual member and the mean of 32 members at $k_c\eta=0.10$ and $t\approx21\,\tau_\eta$, indicated by the circle in (a). (c) Large-scale components ($|\bm{k}|\le k_c$) of the same responses, compared with the optimal-LES response obtained from the same initial perturbation and prescribed large-scale evolution. The rms amplitude of $\delta u_x$ is indicated below each field, together with the cosine similarity of the resolved velocity vector with the optimal-LES response in (c).}
\label{fig:snap}
\end{figure}

Prescribing the large scales could reduce sensitivity by stabilizing each realization or by decorrelating their responses. The first does not occur: member rates of the adjoint-built ensembles differ from $\lref$ by about $15\%$ on average. Figure~\ref{fig:snap}(a) shows that, when only the forced scales $|\bm{k}|\le k_f$ are shared, the coherent energy hardly grows, whereas at synchronization the two growth rates coincide. Figure~\ref{fig:snap}(b) illustrates how, at small $k_c$, individual responses are filled with fine-scale structures that differ between members, and their mean retains only about a quarter of the member amplitude. As shown in figure~\ref{fig:snap}(c), when restricted to the prescribed scales, the mean retains more than half of the member amplitude and is less affected by sampling. The optimal-LES response \citep{LangfordMoser1999} has a cosine similarity of $0.67$ with this resolved mean and nearly the same rms amplitude. Writing (\ref{eq:est}) as $\widehat C=W\bar{A}$, with $W$ the mean of $\|\du_m\|\|\du_{m'}\|$ over distinct pairs and $\bar{A}$ the weighted mean cosine, we find $W/E\ge0.94$ over the fitting interval, so loss of alignment accounts for almost the entire difference between $\lmem$ and $\lcoh$.

\begin{figure}
\centering
\includegraphics[width=\textwidth]{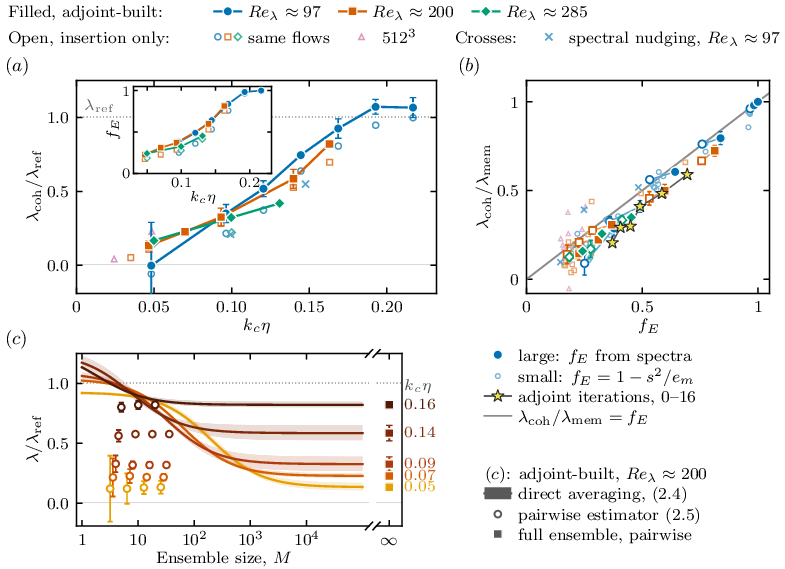}
\caption{(a) Coherent growth rate as a function of the cutoff wavenumber for different Reynolds numbers and ensemble constructions. The inset shows the shared fraction $f_E$ of the unresolved base-flow energy. (b) Ratio of coherent to member growth rates as a function of $f_E$. Lines connect ensembles sharing the same cutoff and reference history, and stars correspond to different numbers of adjoint iterations at $Re_\lambda\approx97$ and $k_c\eta\approx0.12$. Large symbols denote estimates of $f_E$ from time-resolved spectra, and small symbols and crosses denote estimates from $s^2$ and the initial $e_m$. (c) Coherent growth-rate estimates as a function of ensemble size at $Re_\lambda\approx200$, obtained by direct averaging (curves) and pairwise estimation (circles). Squares denote the full-ensemble pairwise estimates. Bands and error bars indicate sampling and reference-history uncertainties.}
\label{fig:ladder}
\end{figure}

Figure~\ref{fig:ladder}(a) shows that the coherent rate rises from nearly zero when only the forced scales are shared to the reference rate at synchronization, across the three flows and over different fitting intervals. We call this scale-dependent recovery the \emph{ladder of chaos}. 

Since each member responds to its own unresolved flow $\bm{y}_m$, the coherent response should depend on how much of the unresolved base flow the members share, measured by the shared fraction of the unresolved base-flow energy,
\begin{equation}
f_E=\frac{\|\bar{\bm{y}}\|^2}{\overline{\|\bm{y}_m\|^2}},\qquad
e_m=\frac{\overline{\|\bm{y}_m\|^2}}{\|\bm{y}^*\|^2},
\label{eq:fE}
\end{equation}
where $\bar{\bm{y}}=\overline{\bm{y}_m}$, $\bm{y}^*=(1-\mathcal{G})\bm{u}^*$ and $e_m$ is the unresolved-energy imbalance. The inset of figure~\ref{fig:ladder}(a) shows that $f_E$ rises continuously from about $0.2$ when few scales are shared to unity at synchronization. The pairwise dispersion of the unresolved scales,
\begin{equation}
s^2=\frac{1}{2M(M-1)}\sum_{m\ne m'}
\frac{\|\bm{y}_m-\bm{y}_{m'}\|^2}{\|\bm{y}^*\|^2}
=e_m\,(1-f_E),
\label{eq:s2def}
\end{equation}
combines the shared fraction with the energy imbalance. With $\|\bar{\bm{y}}\|^2$ estimated over distinct pairs as in (\ref{eq:est}), the identity holds exactly for finite ensembles. We evaluate $s^2$, $f_E$ and $e_m$ over $[10,25]\,\tau_\eta$, estimating the unresolved energies from shell spectra with a lattice-fraction correction for the partially resolved cutoff shell. The resulting estimate of $s^2$ differs from that obtained using the exact projector by $0.015$ (rms). Insertion leaves excess unresolved energy ($e_m$ up to $1.4$), largely removed by adjoint adjustment ($0.93\le e_m\le1.13$). The measure $f_E$ thus separates differences among the unresolved motions from their energy imbalance.

Figure~\ref{fig:ladder}(b) compares the growth-rate ratio with $f_E$, with no fitted parameter. Across Reynolds numbers, cutoffs and constructions, the two follow the empirical relation
\begin{equation}
\lcoh/\lmem\approx f_E.
\label{eq:ratio}
\end{equation}

Figure~\ref{fig:ladder}(c) compares direct averaging and pairwise estimation of the coherent growth rate as functions of ensemble size. At $k_c\eta\approx0.05$, direct averaging is predicted to require $\mathcal{O}(10^4)$ members to recover the coherent rate within $10\%$, whereas the pairwise estimator yields a member-sampling uncertainty of approximately $0.05\lref$ with only 16 members.

\subsection{Energy exchange between coherent and incoherent responses}
\label{sec:law}

To examine the mechanism, decompose the tangent and base flows as $\du_m=\bm{v}+\bm{w}_m$ and $\bm{u}_m=\bar{\bm{u}}+\bm{u}'_m$, with $\bm{v}=\dU$ and $\overline{\bm{w}_m}=\overline{\bm{u}'_m}=0$. For directly inserted ensembles, $\mathcal{G}\bm{u}'_m=0$, but $\bm{w}_m$ is not confined to the unresolved scales. The member energy splits exactly into coherent and incoherent parts, $E=C+I$ with $I=\overline{\|\bm{w}_m\|^2}$. The inviscid tangent operator $-\mathcal{P}[(\bm{a}\cdot\nabla)\bm{b}+(\bm{b}\cdot\nabla)\bm{a}]$ in (\ref{eq:tlm}) separates into advection, $\mathcal{A}(\bm{a};\bm{b})=-\mathcal{P}(\bm{a}\cdot\nabla)\bm{b}$, and stretching, $\mathcal{S}(\bm{a};\bm{b})=-\mathcal{P}(\bm{b}\cdot\nabla)\bm{a}$, of a response $\bm{b}$ by a base flow $\bm{a}$, with $\langle\mathcal{A}(\bm{a};\bm{b}),\bm{b}\rangle=0$. Averaging (\ref{eq:tlm}) gives
\begin{equation}
\partial_t\bm{v}=\mathcal{T}(\bar{\bm{u}})\bm{v}+\bm{r},\quad \bm{r}=\overline{\mathcal{A}(\bm{u}'_m;\bm{w}_m)+\mathcal{S}(\bm{u}'_m;\bm{w}_m)},
\label{eq:mean_tangent}
\end{equation}
and the coherent and incoherent energy budgets,
\begin{gather}
\frac{1}{2}\frac{\mathrm{d}C}{\mathrm{d}t}=C\,(P+R_s-D)+X_a,\qquad
X_a=\tfrac12\big\langle\overline{u'_{m,j}w_{m,i}}\;\partial_jv_i\big\rangle_V,
\label{eq:budget}\\
\frac{1}{2}\frac{\mathrm{d}I}{\mathrm{d}t}=\overline{\langle\mathcal{S}(\bar{\bm{u}};\bm{w}_m)+\mathcal{S}(\bm{u}'_m;\du_m),\bm{w}_m\rangle}-\nu\overline{\|\nabla\bm{w}_m\|^2}-X_a,
\label{eq:exchange}
\end{gather}
where $P=-\langle v_iv_j\bar S_{ij}\rangle_V/(2C)$ is production by the mean strain $\bar S_{ij}=\tfrac12(\partial_j\bar u_i+\partial_i\bar u_j)$, $R_s=\langle\overline{\mathcal{S}(\bm{u}'_m;\bm{w}_m)},\bm{v}\rangle/C$, and $D=\nu\|\nabla\bm{v}\|^2/C$. Thus $\tfrac12\,\mathrm{d}\ln C/\mathrm{d}t=P+R-D$, where the unresolved forcing $R=R_a+R_s$ is the effect of unresolved fluctuations on the coherent response and $R_a=X_a/C$ is its advective part. The advective exchange $X_a$ enters the two budgets with opposite signs and cancels in the member budget,
\begin{equation}
\frac{1}{2}\frac{\mathrm{d}E}{\mathrm{d}t}=-\tfrac12\overline{\langle\delta u_{m,i}(\bar S_{ij}+S'_{m,ij})\delta u_{m,j}\rangle_V}-\nu\overline{\|\nabla\du_m\|^2},
\label{eq:member}
\end{equation}
where $S'_{m,ij}$ is the strain of $\bm{u}'_m$. Normalized by $E$, the two strain terms and the dissipation define $P_m$, $R_m$ and $D_m$, so that $\tfrac12\,\mathrm{d}\ln E/\mathrm{d}t=P_m+R_m-D_m$. The contribution of each budget term to the growth rate is obtained by fitting the slope in time over the same interval used to estimate the growth rate. The energy budgets close within 5 percent of $\lref$.

Equations (\ref{eq:budget})--(\ref{eq:member}) distinguish the roles of strain and advection. Positive production reflects preferential alignment of the perturbation with compressive strain directions. Although advection conserves the energy of each perturbation, it does not conserve the energy of their mean: $X_a$ redistributes energy between the coherent and incoherent responses without changing $E$. Its sign is not fixed by the equations. In all adjoint-built ensembles away from synchronization, $X_a<0$, which drains coherent energy.

\begin{figure}
\centering
\includegraphics[width=\textwidth]{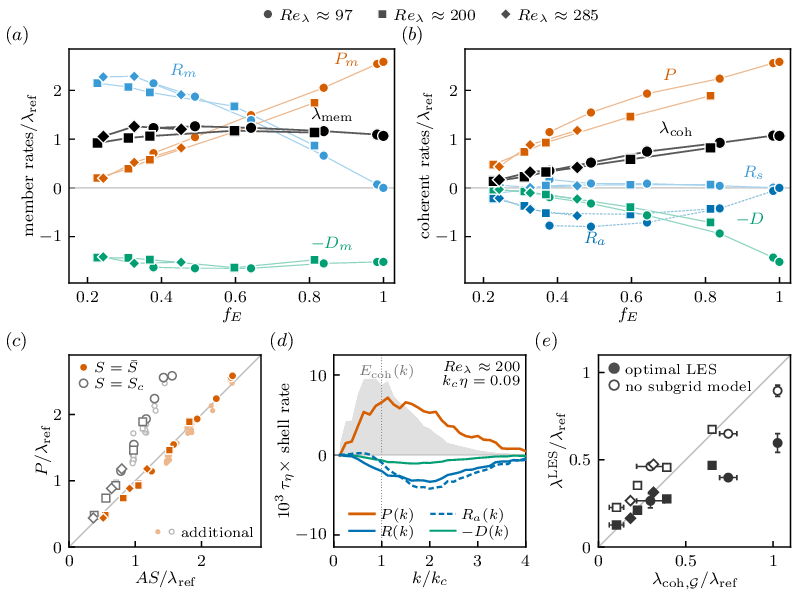}
\caption{Contributions to the growth rates of (a) the member energy and (b) the coherent energy as functions of $f_E$ for the 14 adjoint-built ensembles. (c) $P$ compared with $A\bar S$ (filled) and $AS_c$ (open) for the adjoint-built (large symbols) and additional insertion-only and adjoint-scan ensembles (small symbols). Here $A=0.389$ is the least-squares slope of $P$ on $\bar S$ through the origin for the former. (d) Spectral contributions to the coherent energy budget at $Re_\lambda\approx200$ and $k_c\eta=0.09$. The shaded region shows the coherent energy spectrum $E_{\rm coh}(k)$ on an arbitrary scale, and the dotted line indicates $k_c$. (e) Growth rates of the LES tangents with (filled symbols) and without (open symbols) the optimal-LES subgrid model, compared with $\lcohG$. Error bars in (e) indicate the variation between two fitting intervals. Symbol shapes distinguish Reynolds numbers. Rates in (a,b,c,e) are normalized by $\lref$, and the energy budgets are evaluated over $[21,29]\,\tau_\eta$.}
\label{fig:scaling}
\end{figure}

Figure~\ref{fig:scaling}(a) shows that, as $f_E$ increases, production by the mean-flow strain progressively replaces production by the fluctuating strain, while dissipation and the member growth rate remain nearly unchanged.
Figure~\ref{fig:scaling}(b) demonstrates a different behavior for the coherent response. Production by the mean-flow strain increases substantially, whereas the advective drain remains significant until $f_E$ approaches unity. The small $R_s$, also found in insertion-only ensembles, indicates that the unresolved forcing is dominated by advection: unresolved strain amplifies individual perturbations, whereas unresolved advection suppresses coherent sensitivity. Much of the recovery of coherent sensitivity therefore results from increasing production rather than decreasing cancellation.

The increase in production reflects the hierarchy of strain rates in turbulence: unresolved motions shared by the members add to the strain of the ensemble-mean flow, $\bar S=[\sum_k k^2\bar E(k)]^{1/2}$, with $\bar E(k)$ the shell spectrum of $\bar{\bm{u}}$. Figure~\ref{fig:scaling}(c) shows $P\approx A\bar S$ across Reynolds numbers, cutoffs and ensemble constructions, whereas the strain $S_c$ of the prescribed reference scales falls short. The shared unresolved motions $\bar{\bm{y}}$ contribute half or more of $\bar S^2$ in the adjoint-built ensembles. Without them, $\bar S$ would reduce to $S_c$, of order $\epsilon^{1/3}k_c^{2/3}$ for an inertial-range cutoff by Kolmogorov scaling, but the present simulations do not establish such a scaling of $\lcoh$. The ladder thus reflects the progressively shared action of smaller and faster motions, although the energy budget does not by itself yield (\ref{eq:ratio}).

Although the advective exchange substantially drains coherent energy, its contribution to incoherent energy is relatively small: $-X_a/E=-R_a\,C/E$, with $C\ll I$ away from synchronization. The exchange supplies less than $1\%$ of the strain production into the incoherent response for $f_E<0.4$ and at most $20\%$ across the ensembles. Incoherent energy growth is thus sustained primarily by strain production.

Figure~\ref{fig:scaling}(d) shows that much of the production and cancellation occurs above $k_c$. Here $P(k)$ includes mean-flow advection, which integrates to zero. In the energy budget, the advective drain is equivalent to that of an additional diffusivity $\kappa_{\rm eq}=-\nu R_a/D$ ($1\lesssim\kappa_{\rm eq}/\nu\lesssim7$ at $k_c\eta\lesssim0.15$), consistent with eddy diffusion without establishing a local closure.

\section{Implications for coarse-grained dynamics and estimation}
\label{sec:les}

\subsection{Sampling cost and optimal LES}
\label{sec:oles}

For direct averaging, the horizon at which $E/C=M+1$ in (\ref{eq:finite}) increases by $\Delta H\approx\ln2/[2(\lmem-\lcoh)]$ per doubling of $M$ for large $M$ and nearly constant rates, or $2.3$--$3.7\,\tau_\eta$ for $k_c\eta\lesssim0.1$. With $E$ and $C$ from 32 members, (\ref{eq:finite}) reproduces the growth rates of means of up to 32 held-out members within $0.04\lref$ at $Re_\lambda\approx97$.

Field reconstruction remains costly, motivating a coarse-grained alternative. Projecting (\ref{eq:mean_tangent}) onto the prescribed scales gives, for the insertion-conditioned ensembles,
\begin{equation}
\partial_t\mathcal{G}\bm{v}=\mathcal{G}\mathcal{T}(\mathcal{G}\bm{u}^*)\mathcal{G}\bm{v}+\bm{q}_{\rm coh},\quad \bm{q}_{\rm coh}=\mathcal{G}[\mathcal{T}_0(\mathcal{G}\bm{u}^*)(1-\mathcal{G})\bm{v}+\mathcal{T}_0(\bar{\bm{y}})\bm{v}+\bm{r}],
\label{eq:resolved_tangent}
\end{equation}
where $\mathcal{T}_0$ is the inviscid tangent operator. A practical model of $\bm{q}_{\rm coh}$ is the linear optimal LES of \citet{LangfordMoser1999}, whose subgrid force multiplies each resolved Fourier mode by a real isotropic kernel $\mathcal{K}(|\bm{k}|)$ fitted by least squares to $\mathcal{G}[\mathcal{N}(\bm{u})-\mathcal{N}(\mathcal{G}\bm{u})]$ in DNS snapshots. Figure~\ref{fig:snap}(c) shows that the LES tangent, evolved along the prescribed history from the same resolved initial perturbation, is closer to $\mathcal{G}\bm{v}$ than to a member. Figure~\ref{fig:scaling}(e) compares its growth rate, and that of the LES tangent without a subgrid model ($\bm{q}_{\rm coh}=\bm{0}$), with $\lcohG$, half the least-squares slope of $\ln\|\mathcal{G}\dU\|^2$. For $k_c\eta\lesssim0.1$, the optimal-LES tangent approximates the resolved coherent rate within about $20\%$, whereas the tangent without a subgrid model grows too rapidly. The kernel removes energy, consistent with the eddy-diffusive drain of coherent energy at small $k_c$. As the members share more of their unresolved motions, however, the optimal-LES tangent overdamps the coherent response. A scale-split budget at $Re_\lambda\approx200$ shows that $\bm{q}_{\rm coh}$ in the DNS removes much less energy than the kernel and, at $k_c\eta\approx0.16$, supplies energy, because the coupling to the shared unresolved base flow $\bar{\bm{y}}$ and to the unresolved coherent response $(1-\mathcal{G})\bm{v}$ outweighs the drain by $\bm{r}$. A dissipative kernel cannot represent this supply.

\subsection{Adjoint estimation and multiscale optimization}

Adjoint estimation inherits the sampling cost of direct averaging because the gradient of an averaged objective involves the mean tangent. For $J=\overline{\langle\bm{g},\bm{u}_m(t_1)\rangle}$, with member tangent propagators $\mathsfbi{L}_m$ over $[0,t_1]$ and fixed conditioning forces and ensemble distribution, $\delta J=\langle\overline{\mathsfbi{L}}^{\top}\bm{g},\du_0\rangle$, so the gradient with respect to $\du_0$ is $\overline{\mathsfbi{L}}^{\top}\bm{g}$ \citep{Eyink2004}, whose finite-ensemble estimates share this noise. Because coherent sensitivity grows slowly under coarse conditioning, coarse-to-fine adjoint optimization might use longer horizons at coarse levels, which remains to be shown.

\section{Conclusions}
\label{sec:conc}

Prescribing the large-scale history of turbulence reveals a ladder of coherent sensitivity: individual responses retain approximately the reference rate, while their mean grows more slowly until the unresolved scales synchronize. The ratio of coherent to member growth rates approximately follows the fraction of the unresolved base-flow energy shared by the members. The energy budgets show that unresolved strain amplifies individual responses, while unresolved advection transfers energy from the coherent to the incoherent response, strongly draining the former while adding little to the latter. As conditioning increases, mean-strain production replaces fluctuating-strain production, keeping the member rate nearly constant and driving much of the coherent recovery. Pairwise estimation measures the coherent rate with small ensembles, and optimal LES approximates the resolved coherent rate at small $k_c$. These results suggest multiscale adjoint estimation and optimization, yet to be tested.

\backsection[Acknowledgements]{Computations used SDSU Fermi and SDSC Expanse (NSF ACCESS allocation MCH260115). Generative AI tools (Anthropic Claude Opus 5.5 and OpenAI ChatGPT) assisted with data analysis, visualization and organization, and with drafting and editing of the paper; the authors verified all results and text and take full responsibility.}

\backsection[Funding]{This work was supported by the US National Science Foundation (grants 2332057 and 2431610).}

\backsection[Declaration of interests]{The authors report no conflict of interest.}

\backsection[Data availability statement]{Data are available from the corresponding author on reasonable request.}

\bibliographystyle{jfm}
\bibliography{refs}

\end{document}